%% file: main.tex
\documentclass[conference]{IEEEtran}

\IEEEoverridecommandlockouts
\renewcommand\IEEEkeywordsname{Keywords}

\usepackage[utf8]{inputenc}
\usepackage[T1]{fontenc}
\usepackage[american]{babel}

\usepackage{amsmath}
\usepackage{amssymb}
\usepackage{amsfonts}
\usepackage{mathtools}
\usepackage{exscale}

\usepackage{graphicx}

\usepackage{algorithm}
\usepackage{algpseudocode}

\usepackage{cite}
\usepackage{url}
\usepackage{textcomp}

\usepackage{scalerel}
\usepackage{tikz}
\usetikzlibrary{svg.path,arrows.meta,calc,decorations.pathreplacing,shadings}

\definecolor{orcidlogocol}{HTML}{A6CE39}

\tikzset{
  orcidlogo/.pic={
    \fill[orcidlogocol]
    svg{
      M256,128c0,70.7-57.3,128-128,128
      C57.3,256,0,198.7,0,128
      C0,57.3,57.3,0,128,0
      C198.7,0,256,57.3,256,128z
    };

    \fill[white]
    svg{
      M86.3,186.2H70.9V79.1h15.4v48.4V186.2z
    }
    svg{
      M108.9,79.1h41.6c39.6,0,57,28.3,57,53.6
      c0,27.5-21.5,53.6-56.8,53.6h-41.8V79.1z
      M124.3,172.4h24.5c34.9,0,42.9-26.5,42.9-39.7
      c0-21.5-13.7-39.7-43.7-39.7h-23.7V172.4z
    }
    svg{
      M88.7,56.8c0,5.5-4.5,10.1-10.1,10.1
      c-5.6,0-10.1-4.6-10.1-10.1
      c0-5.6,4.5-10.1,10.1-10.1
      C84.2,46.7,88.7,51.3,88.7,56.8z
    };
  }
}

\newcommand\orcid[1]{%
\href{https://orcid.org/#1}{%
\mbox{%
\scalerel*{%
\begin{tikzpicture}[yscale=-1,transform shape]
\pic{orcidlogo};
\end{tikzpicture}
}{|}%
}}%
}

\usepackage[bookmarks=false]{hyperref}

\def\BibTeX{%
{\rm B\kern-.05em{\sc i\kern-.025em b}\kern-.08em
T\kern-.1667em\lower.7ex\hbox{E}\kern-.125emX}%
}

\makeatletter

\let\old@ps@headings\ps@headings
\let\old@ps@IEEEtitlepagestyle\ps@IEEEtitlepagestyle

\def\confheader#1{%
    \def\ps@headings{%
        \old@ps@headings%
        \def\@oddhead{\strut\hfill#1\hfill\strut}%
        \def\@evenhead{\strut\hfill#1\hfill\strut}%
    }%

    \def\ps@IEEEtitlepagestyle{%
        \old@ps@IEEEtitlepagestyle%
        \def\@oddhead{\strut\hfill#1\hfill\strut}%
        \def\@evenhead{\strut\hfill#1\hfill\strut}%
    }%

    \ps@headings%
}

\makeatother

\confheader{%
11th Workshop on Communication Networks and Power Systems (WCNPS 2026)
}

\begin{document}
\title{Finite-Blocklength URLLC Beamforming for Full-Duplex LEO Satellite Systems with Non-Reciprocal BD-RIS}

\author{
\IEEEauthorblockN{
Muhammad Shoaib Ayub
\orcid{0000-0002-6566-8832}\IEEEauthorrefmark{2},
Rehan Khan
\orcid{0009-0002-2429-1669}\IEEEauthorrefmark{2},
Nouman Ijaz
\orcid{0009-0005-0218-2965}\IEEEauthorrefmark{2},\\
Rana Muhammad Subhan
\orcid{0009-0006-3453-4707}\IEEEauthorrefmark{2},
Muhammad Arslan
\orcid{0009-0004-9435-3006}\IEEEauthorrefmark{2},
Insoo Koo
\orcid{0000-0001-7476-8782}\IEEEauthorrefmark{2},
Felipe Augusto Pereira de Figueiredo
\orcid{0000-0002-2167-7286}\IEEEauthorrefmark{1}\IEEEauthorrefmark{3}
}

\IEEEauthorblockA{
School of Electrical Engineering, University of Ulsan,
Ulsan, South Korea\IEEEauthorrefmark{2}\\
National Institute of Telecommunications (INATEL),
Santa Rita do Sapucaí, MG, Brazil\IEEEauthorrefmark{3}\\
Email: felipe.figueiredo@inatel.br\IEEEauthorrefmark{1}
}
}
\IEEEoverridecommandlockouts
\IEEEpubid{\makebox[\columnwidth]{979-8-3195-1550-6/26/\$31.00 $\copyright$2026 IEEE} \hspace{\columnsep}\makebox[\columnwidth]{ }}

\maketitle

\begin{abstract}
We study ultra-reliable low-latency communication (URLLC) in an in-band full-duplex (FD) low-earth-orbit (LEO) satellite whose transmit and receive feeds illuminate an on-board non-reciprocal beyond-diagonal reconfigurable intelligent surface (NR-BD-RIS). Its asymmetric unitary scattering matrix shapes the uplink (UL) and downlink (DL) cascaded channels independently under residual self-interference (SI). For a given blocklength and block-error-rate (BLER) target, we maximize a weighted sum of the DL and UL minimum finite-blocklength (FBL) rates over the satellite precoder, UL powers, receive combiners, and block-unitary scattering matrix, using an alternating projected-gradient (APG) algorithm with a Shannon-rate warm start, closed-form MMSE combiners, projected Adam updates, polar retraction, and reciprocal-first continuation. A paired Monte-Carlo study of a 600\,km, 10.5\,GHz link with equal iteration budgets for all schemes shows that FD with BD-RIS outperforms half duplex by 72\%--93\% in weighted rate, that diagonal RIS loses the UL at the default point, and that Shannon-rate evaluation overestimates the achievable URLLC rate by 23\% (86\% on the UL). Non-reciprocity changes the weighted rate by $-1.9\%$ to $+2.4\%$, a gain that about 0.1\,dB of extra insertion loss offsets; an FBL-aware objective offers no gain over a Shannon-objective design evaluated with FBL rates. FD operation further requires at least $K_d+K_u$ receive antennas and an SI-channel estimate whose unknown part remains well below the noise.
\end{abstract}


\section{Introduction}

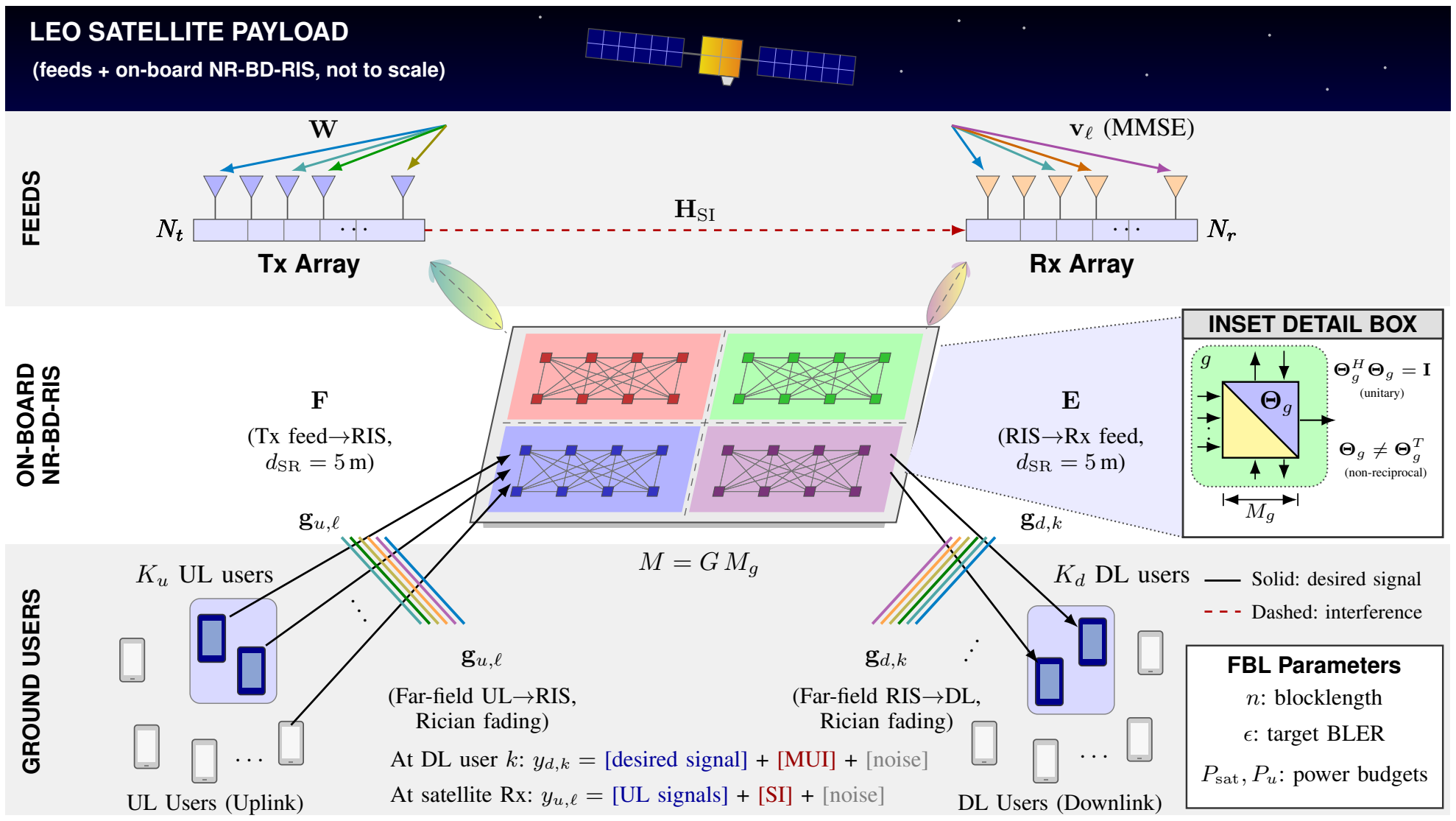
\begin{figure*}[!t]
\centering
\resizebox{0.72\textwidth}{!}{\input{fig_sysmodel2.tex}}
\caption{System model: an in-band FD LEO satellite whose $N_t$ transmit and $N_r$ receive feed arrays illuminate a satellite-mounted, group-connected NR-BD-RIS at distance $d_{\mathrm{SR}}$. All user signals traverse the RIS: DL signals see $\mathbf{\Theta}$, UL signals see $\mathbf{\Theta}^T$, and residual SI $\mathbf{H}_{\mathrm{SI}}$ couples the transmit feed to the receive feed. The inset shows the block-diagonal scattering matrix.}
\label{fig:sysmodel}
\end{figure*}

Ultra-reliable low-latency communication (URLLC) is a key 5G-Advanced/6G service, and extending it to non-terrestrial networks (NTNs) is important for ubiquitous connectivity~\cite{3gpp-ntn}. Low-earth-orbit (LEO) satellites reduce propagation delay, but severe path loss, Doppler, and fast-changing geometry complicate reliable short-packet transmission. In-band full-duplex (FD) supports simultaneous uplink (UL) and downlink (DL) on the same resource, at the cost of self-interference (SI) that couples the DL beamformer to UL detection and motivates joint beamforming and SI mitigation~\cite{salem-tw-25,salem-cluster-tw-25,liu-isac-tw-25,zhou-twc-26,sharma-globecom25w}. Existing RIS-assisted FD designs are mostly terrestrial and do not capture the combined SI, LEO-link, and URLLC constraints.

Beyond-diagonal RIS (BD-RIS) couples surface elements through a reconfigurable impedance network, adding spatial degrees of freedom for beamforming and interference control, e.g., for satellite security, robust transmission, and wideband OFDM~\cite{guo-tw-26,asif-tw-26,yuan-globecom25}. A reciprocal BD-RIS applies the same response in both directions, whereas a non-reciprocal BD-RIS (NR-BD-RIS) uses an asymmetric unitary scattering matrix with direction-dependent responses~\cite{liu-tw-26}, which suits FD because UL and DL traverse the surface oppositely. The existing NR-BD-RIS FD design~\cite{liu-tw-26}, however, maximizes Shannon rate and omits the finite-blocklength (FBL) penalty of URLLC.

FBL theory captures the blocklength $n$ and block error probability $\epsilon$, which is essential for short packets~\cite{polyanskiy}. FBL-aware designs have considered RIS-assisted broadcast channels, cooperative NOMA, massive MIMO, and cell-free systems~\cite{soleymani-tw-26,zheng-tw-25,chen-tw-25,sarkar-globecom25w,mondal-globecom25,ou-twc-25,lu-twc-26}, but not an in-band FD satellite receiver whose residual SI depends on the jointly optimized DL precoder, while the NR-BD-RIS satellite design of~\cite{liu-tw-26} imposes no short-packet reliability constraint.

\textit{Contributions.} We formulate, solve, and stress-test FBL URLLC beamforming for an in-band FD LEO satellite with an on-board group-connected NR-BD-RIS:
\begin{itemize}
\item We derive the residual-SI-coupled UL/DL SINRs and per-user FBL rates for a given BLER target and blocklength, and formulate a weighted DL/UL max-min FBL problem over the precoder, UL powers, combiners, and asymmetric block-unitary scattering matrix.
\item We develop an APG algorithm with a Shannon warm start, closed-form MMSE receivers, projected Adam updates, polar retraction, and reciprocal-first continuation.
\item We compare reciprocal BD-RIS, diagonal RIS, Shannon-objective, and half-duplex (HD) designs on common channel realizations with equal iteration budgets, across power, blocklength, BLER, RIS size, residual SI, and group size.
\item We quantify insertion-loss, receive-antenna, and SI channel-state-information (SI-CSI) requirements and the sensitivity to smoothing and initialization.
\end{itemize}

\textit{Notation:} $(\cdot)^H$, $\|\cdot\|_F$, $\mathcal{U}(m)$, and $Q(\cdot)$ denote Hermitian transpose, Frobenius norm, the $m\times m$ unitary group, and the Gaussian Q-function, respectively.

\section{System Model}
\label{sec:model}

\subsection{Network and Channel Model}

We consider the FD LEO satellite in Fig.~\ref{fig:sysmodel}. As in~\cite{liu-tw-26}, the NR-BD-RIS is mounted on the satellite; the satellite carries $N_t$ transmit and $N_r$ receive feed antennas and a group-connected NR-BD-RIS with $M$ elements in $G$ groups of $M_g=M/G$ elements. The scattering matrix is
\begin{equation}
\mathbf{\Theta} = \mathrm{blkdiag}(\mathbf{\Theta}_1,\ldots,\mathbf{\Theta}_G),
\quad \mathbf{\Theta}_g^H\mathbf{\Theta}_g = \mathbf{I}_{M_g},
\label{eq:theta}
\end{equation}
where each block is unitary but not required to be symmetric---the defining non-reciprocal feature~\cite{liu-tw-26}. Physically, a reconfigurable impedance network with non-reciprocal elements (e.g., gyrators) yields different responses for opposite incident directions. Reciprocal BD-RIS additionally imposes $\mathbf{\Theta}_g=\mathbf{\Theta}_g^T$, whereas diagonal RIS restricts each block to $\mathrm{diag}(e^{j\phi_1},\ldots,e^{j\phi_{M_g}})$.

The feeds illuminate the RIS at a short on-board distance $d_{\mathrm{SR}}$, and the RIS forms the user-facing beams in the manner of a reconfigurable reflectarray. Hence, there is no direct feed--user path, and every DL and UL signal traverses the surface; this follows from the payload architecture rather than from terrestrial blockage. The satellite serves $K_d$ DL and $K_u$ UL single-antenna users on the same time-frequency resource. Let $\mathbf{F}\in\mathbb{C}^{M\times N_t}$ be the Tx-feed--RIS channel, $\mathbf{g}_{d,k}\in\mathbb{C}^{M}$ the RIS--DL-user-$k$ channel, $\mathbf{g}_{u,\ell}\in\mathbb{C}^{M}$ the UL-user-$\ell$--RIS channel, and $\mathbf{E}\in\mathbb{C}^{N_r\times M}$ the RIS--Rx-feed channel. $\mathbf{F}$ and $\mathbf{E}$ span $d_{\mathrm{SR}}$, whereas $\mathbf{g}_{d,k}$ and $\mathbf{g}_{u,\ell}$ span the satellite--user slant range; all are Rician-faded with the large-scale gains given in Section~\ref{sec:sim}.

Residual SI after passive isolation and analog/digital cancellation is modeled by $\mathbf{H}_{\mathrm{SI}}\in\mathbb{C}^{N_r\times N_t}$, a complex Gaussian matrix scaled so that $\|\mathbf{H}_{\mathrm{SI}}\|_F^2P_{\mathrm{sat}}/N_t=N_r\rho_{\mathrm{SI}}\sigma^2$; i.e., an isotropic full-power transmission leaves residual SI of $\rho_{\mathrm{SI}}\sigma^2$ per receive antenna, where $\rho_{\mathrm{SI}}$ is the residual SI-to-noise ratio. Loop interference reflected by the RIS into the receive feed~\cite{liu-tw-26} is not modeled separately; we assume it is suppressed together with the direct coupling and lumped into $\mathbf{H}_{\mathrm{SI}}$.

\subsection{Signal Model and SINR}

Let $\mathbf{W}=[\mathbf{w}_1,\ldots,\mathbf{w}_{K_d}]\in\mathbb{C}^{N_t\times K_d}$ satisfy $\|\mathbf{W}\|_F^2\leq P_{\mathrm{sat}}$, and let $0\leq p_\ell\leq P_u$ be UL-user-$\ell$ power. The effective DL and UL channels are, respectively,
\begin{equation}
\mathbf{h}_{d,k}^H=\mathbf{g}_{d,k}^H\mathbf{\Theta}\mathbf{F}\in\mathbb{C}^{1\times N_t},
\end{equation}
\begin{equation}
\mathbf{h}_{u,\ell}=\mathbf{E}\mathbf{\Theta}^T\mathbf{g}_{u,\ell}\in\mathbb{C}^{N_r}.
\end{equation}
The transpose arises because the UL traverses the surface in reverse.

Interchanging input and output ports maps $\mathbf{b}=\mathbf{\Theta}\mathbf{a}$ to $\mathbf{b}'=\mathbf{\Theta}^T\mathbf{a}'$ in reverse~\cite{liu-tw-26}; reciprocity forces $\mathbf{\Theta}=\mathbf{\Theta}^T$.

The SINR of DL user $k$ is
\begin{equation}
\gamma_{d,k} = \frac{|\mathbf{h}_{d,k}^H\mathbf{w}_k|^2}
{\sum_{j\neq k}|\mathbf{h}_{d,k}^H\mathbf{w}_j|^2 + \sigma^2},
\label{eq:sinr-dl}
\end{equation}
where UL-to-DL co-channel interference at the ground is neglected because the terminals use directional antennas pointed at the satellite and are typically tens of kilometers apart. With linear combiner $\mathbf{v}_\ell$ for UL user $\ell$, the UL SINR is
\begin{equation}
\gamma_{u,\ell} = \frac{p_\ell|\mathbf{v}_\ell^H\mathbf{h}_{u,\ell}|^2}
{\mathbf{v}_\ell^H\!\left(\sum_{i\neq\ell}p_i\mathbf{h}_{u,i}\mathbf{h}_{u,i}^H
+ \mathbf{H}_{\mathrm{SI}}\mathbf{W}\mathbf{W}^H\mathbf{H}_{\mathrm{SI}}^H
+ \sigma^2\mathbf{I}\right)\!\mathbf{v}_\ell}.
\label{eq:sinr-ul}
\end{equation}
Here, $\mathbf{H}_{\mathrm{SI}}\mathbf{W}\mathbf{W}^H\mathbf{H}_{\mathrm{SI}}^H$ couples the DL precoder into the UL receiver.

\subsection{Finite-Blocklength Rate}

For a quasi-static channel with SINR $\gamma$, blocklength $n$, and BLER target $\epsilon$, the normal approximation gives the achievable FBL rate~\cite{polyanskiy}
\begin{equation}
R(\gamma,n,\epsilon) = \left[
\log_2(1+\gamma) - \sqrt{\frac{V(\gamma)}{n}}\,Q^{-1}(\epsilon)
\right]^+,
\label{eq:fbl}
\end{equation}
where $V(\gamma)=(\log_2 e)^2(1-(1+\gamma)^{-2})$ is the channel dispersion and $[x]^+=\max(x,0)$. The second term is the back-off due to finite $n$ and nonzero $\epsilon$; unlike Shannon rate, \eqref{eq:fbl} can become zero when the available SINR cannot support the target $(n,\epsilon)$ pair. Interference and residual SI are treated as Gaussian noise, which yields achievable rates for Gaussian codebooks with nearest-neighbor decoding~\cite{lapidoth}. The omitted third-order term ($\tfrac{1}{2n}\log_2 n\approx0.02$\,bpcu at $n=200$ for AWGN) is positive~\cite{polyanskiy}, so \eqref{eq:fbl} is mildly conservative, but at the low UL rates here it is an engineering estimate rather than a tight bound.

\section{Problem Formulation}
\label{sec:problem}

For a given blocklength $n$ (the latency budget) and BLER target $\epsilon$, we maximize a weighted sum of the DL and UL minimum FBL rates, i.e., max-min fairness within each direction:
\begin{subequations}
\begin{align}
\max_{\mathbf{W},\mathbf{p},\{\mathbf{v}_\ell\},\{\mathbf{\Theta}_g\}}
\quad & \alpha_d \min_{k} R(\gamma_{d,k},n,\epsilon)
+ \alpha_u \min_{\ell} R(\gamma_{u,\ell},n,\epsilon) \\
\mathrm{s.t.}\quad
& \|\mathbf{W}\|_F^2 \leq P_{\mathrm{sat}},\quad
0\leq p_\ell \leq P_u,\ \forall\ell, \\
& \mathbf{\Theta}_g^H\mathbf{\Theta}_g = \mathbf{I}_{M_g},\ \forall g,
\end{align}
\label{eq:problem}
\end{subequations}
where $\alpha_d+\alpha_u=1$ and $\alpha_d,\alpha_u\geq0$. We use $\alpha_d=\alpha_u=0.5$; other weights trace the convex hull of the DL--UL FBL trade-off. Because the objective sums the two direction-wise minima, the optimizer may trade one direction against the other and can even drive the UL minimum to zero when the UL cannot compete (Section~\ref{sec:sim}); a per-direction minimum-rate constraint would prevent this and is left for future work. Since each user is assigned the rate~\eqref{eq:fbl}, its BLER target is met by construction. Problem~\eqref{eq:problem} is non-convex because of the SINR ratios, the inner minima, the FBL dispersion term, and the unitary-manifold constraints.

\textit{SI mitigation.} SI is handled at two levels. Passive isolation and analog/digital cancellation reduce it to the residual $\mathbf{H}_{\mathrm{SI}}$ before baseband processing; these stages are fixed and not optimized here. The residual is then mitigated inside~\eqref{eq:problem}: the term $\mathbf{H}_{\mathrm{SI}}\mathbf{W}\mathbf{W}^H\mathbf{H}_{\mathrm{SI}}^H$ in~\eqref{eq:sinr-ul} makes every UL rate depend on $\mathbf{W}$, so the precoder update trades DL gain against the SI it creates, while the MMSE combiners of Section~\ref{sec:algo} suppress the residual SI spatially. Since this SI covariance has rank at most $K_d$, a receiver that knows $\mathbf{H}_{\mathrm{SI}}$ can null it and still retain $N_r-K_d$ dimensions, enough for $K_u$ UL users when $N_r\geq K_d+K_u$.

\section{Proposed APG Algorithm}
\label{sec:algo}

We solve~\eqref{eq:problem} by APG over four blocks using the differentiable smooth-min surrogate
\begin{equation}
\mathrm{smin}_\beta(\{x_i\})=-\tfrac{1}{\beta}\log\sum_i e^{-\beta x_i},
\end{equation}
with $\beta=20$. For $K$ users, $\min_i x_i-\frac{\ln K}{\beta}\leq\mathrm{smin}_\beta(\{x_i\})\leq\min_i x_i$, so with $K_d=K_u=2$ the surrogate underestimates each minimum by at most $\ln2/\beta\approx0.035$\,bpcu, about $1\%$ of the default DL minimum rate in bits per channel use (bpcu) and $9\%$ of the UL one. Its gradient weights user $i$ by $e^{-\beta x_i}/\sum_j e^{-\beta x_j}$, so users within about $1/\beta=0.05$\,bpcu of the minimum share each update. Measured over $\beta\in\{5,10,50,100\}$, the exact objective changes by $-0.5\%$ to $+1.2\%$ relative to $\beta=20$ (Table~\ref{tab:robust}), so $\beta=20$ is slightly conservative; it is used for all schemes. The surrogate only steers the optimization: all reported rates use the exact minimum. Optimization uses the unclamped FBL expression to avoid the zero-gradient region introduced by $[\cdot]^+$; the nonnegative clamp is applied only when reporting achievable rates.

\textit{UL combiners.} For fixed $(\mathbf{W},\mathbf{p},\mathbf{\Theta})$, the SINR-maximizing combiner is the MMSE receiver
\begin{equation}
\mathbf{v}_\ell = \left(\sum_i p_i\mathbf{h}_{u,i}\mathbf{h}_{u,i}^H
+ \mathbf{H}_{\mathrm{SI}}\mathbf{W}\mathbf{W}^H\mathbf{H}_{\mathrm{SI}}^H
+ \sigma^2\mathbf{I}\right)^{-1}\!\!\mathbf{h}_{u,\ell},
\end{equation}
available in closed form up to an arbitrary nonzero scaling.

\textit{Precoders and powers.} $\mathbf{W}$ and $\mathbf{p}$ are updated by Adam steps on the smooth FBL objective. Each unconstrained step is followed by projection of $\mathbf{W}$ onto the Frobenius ball $\|\mathbf{W}\|_F^2\leq P_{\mathrm{sat}}$ and of $\mathbf{p}$ onto the box $[0,P_u]^{K_u}$, ensuring feasibility after every block update. We use Adam with $(\beta_1,\beta_2)=(0.9,0.999)$, learning rate 0.1 for $\mathbf{W}$, $\mathbf{p}$, and $\{\mathbf{\Theta}_g\}$ (doubled for diagonal-RIS phases), no step-size schedule, $T_{\mathrm{warm}}=15$, and $T_{\mathrm{out}}=25$. Each outer iteration performs 3, 3, and 6 inner Adam steps on $\mathbf{W}$, $\mathbf{p}$, and $\{\mathbf{\Theta}_g\}$, respectively; a stage stops early if the objective changes by less than $10^{-5}$, and its best iterate is returned. No line search is used; Fig.~\ref{fig:conv} confirms empirical stabilization.

\textit{NR-BD-RIS.} Each $\mathbf{\Theta}_g$ is updated by an Adam step in the ambient space followed by polar retraction
$\mathbf{\Theta}_g \leftarrow \mathbf{U}_g\mathbf{V}_g^H$ from the singular value decomposition (SVD)
$\mathbf{\Theta}_g=\mathbf{U}_g\mathbf{\Sigma}_g\mathbf{V}_g^H$,
which is the Euclidean projection onto $\mathcal{U}(M_g)$.
Reciprocal BD-RIS uses the parameterization $\mathbf{\Theta}_g=\mathbf{U}_g\mathbf{U}_g^T$ with polar-retracted $\mathbf{U}_g$, thereby enforcing symmetry and unitarity simultaneously; diagonal RIS uses unit-modulus phases and cannot exploit inter-element coupling.

\textit{Initialization.} A Householder matrix per group aligns its dominant incident and desired outgoing directions. A Shannon-objective ($Q^{-1}(\epsilon)=0$) APG run then gives a stable warm start before the FBL penalty is activated. The reciprocal BD-RIS is optimized next, and its solution initializes NR-BD-RIS fine-tuning, so the NR design starts at the reciprocal objective value.

\textit{Remark (Fair comparison).} Symmetric unitaries are NR-feasible, so the reciprocal-first continuation lets the NR stage start from, and never fall below, its reciprocal starting point. For each channel realization, the NR stage output is kept only if it improves on its reciprocal starting point; otherwise the reciprocal solution, which is also NR-feasible, is used. To remove budget effects, the reciprocal and diagonal baselines run $T_{\mathrm{warm}}+2T_{\mathrm{out}}$ outer iterations, the same total as the proposed pipeline. The Shannon-design baseline runs the identical pipeline with $Q^{-1}(\epsilon)=0$ in every stage and is then evaluated with~\eqref{eq:fbl}, so its gap to the proposed design isolates the effect of the FBL objective.

\textit{Complexity.} Each iteration requires $G$ size-$M_g$ SVDs, cascaded-channel products, and $K_u$ size-$N_r$ MMSE solves, with dominant cost $\mathcal{O}(M^2(N_t+N_r)+MM_g^2)$, as in BD-RIS methods~\cite{liu-tw-26}. In our unoptimized PyTorch implementation on one CPU core, a complete solution (65 outer iterations) takes about 1.7\,s per channel realization when 50 realizations are processed as a batch; Section~\ref{sec:disc} discusses real-time execution. Algorithm~\ref{alg:apg} summarizes the procedure.

\begin{algorithm}[!t]
\caption{FBL-aware APG for FD LEO URLLC with NR-BD-RIS}
\label{alg:apg}
\begin{algorithmic}[1]
\State Initialize $\{\mathbf{\Theta}_g\}$ by Householder alignment; initialize $\mathbf{W}$ by full-power maximum-ratio transmission (MRT) with $\|\mathbf{W}\|_F^2=P_{\mathrm{sat}}$; set $\mathbf{p}=\frac{P_u}{2}\mathbf{1}$.
\State \textbf{Shannon warm start:} run APG with $Q^{-1}(\epsilon)=0$ for $T_{\mathrm{warm}}$ iterations.
\State \textbf{Reciprocal baseline:} optimize $\mathbf{\Theta}_g=\mathbf{U}_g\mathbf{U}_g^T$ on the FBL objective for $T_{\mathrm{out}}$ iterations.
\State \textbf{NR initialization:} set $\mathbf{\Theta}_g\leftarrow\mathbf{U}_g\mathbf{U}_g^T$, a feasible symmetric NR point.
\State \textbf{FBL fine-tuning:} for $t=1,\ldots,T_{\mathrm{out}}$:
\State \quad Update $\{\mathbf{v}_\ell\}$ using the closed-form MMSE receiver.
\State \quad Adam-update $\mathbf{W}$ and project onto $\|\mathbf{W}\|_F^2\leq P_{\mathrm{sat}}$.
\State \quad Adam-update $\mathbf{p}$ and project onto $[0,P_u]^{K_u}$.
\State \quad Adam-update $\{\mathbf{\Theta}_g\}$ and polar-retract each block onto $\mathcal{U}(M_g)$.
\State Per realization, keep the NR best iterate if it improves on the reciprocal objective; otherwise keep the reciprocal solution.
\State Output $\mathbf{W},\mathbf{p},\{\mathbf{v}_\ell\},\{\mathbf{\Theta}_g\}$.
\end{algorithmic}
\end{algorithm}

\section{Simulation Results}
\label{sec:sim}

Table~\ref{tab:params} lists the default settings, including a very-small-aperture-terminal (VSAT) class 33\,dBm UL terminal. Users are uniformly distributed in a 150\,km-radius disk around the sub-satellite point, so satellite--user slant ranges are 600--618\,km, and the feed--RIS distance is $d_{\mathrm{SR}}=5$\,m. Large-scale gains combine free-space path loss~\cite{3gpp-ntn}, a 3\,dB rain/atmospheric margin, 30/33.4\,dBi satellite transmit/receive antenna gains, and 10\,dBi directional VSAT-class terminals; small-scale fading is Rician with a 10\,dB factor, whose line-of-sight (LoS) component has independent uniform phases across elements (array geometry is not modeled), and the noise PSD excludes the receiver noise figure. The Rician far-field model of $\mathbf{F}$ and $\mathbf{E}$ is an approximation: arranged as a $16\times16$ half-wavelength array, the RIS has a 0.23\,m side and a 0.32\,m diagonal, i.e., a Fraunhofer distance of 3.7--7.3\,m, comparable to $d_{\mathrm{SR}}$. With $\sigma^2=-114$\,dBm over 1\,MHz, the nominal $\rho_{\mathrm{SI}}=10$\,dB corresponds to $-104$\,dBm of residual SI per receive antenna. Relative to $P_{\mathrm{sat}}=50$\,dBm, this requires about 154\,dB of total transmit--receive suppression from passive isolation (feed separation, shielding, and polarization) and analog and digital cancellation, versus a total SI (direct plus RIS loop) 20\,dB above the noise in~\cite{liu-tw-26}. Fig.~\ref{fig:si} therefore extends $\rho_{\mathrm{SI}}$ to 50\,dB, i.e., 40\,dB less suppression. All results use the same 50 channel seeds for every scheme and sweep (identical realizations except in the $M$ and $N_r$ sweeps), so the default point coincides in all figures and tables and comparisons are paired. Each scheme is re-optimized at every swept value, and error bars show $\pm1$ standard error of the sample mean. The half-duplex (HD) baseline equally time-shares DL-only and UL-only phases, each optimized by the same APG procedure with $(\alpha_d,\alpha_u)=(1,0)$ and $(0,1)$ and $\mathbf{H}_{\mathrm{SI}}=\mathbf{0}$; its reported rate is the phase average. HD thus benefits from interference-free, direction-specific optimization.

\begin{table}[!t]
\centering
\caption{Simulation parameters.}
\label{tab:params}
\begin{tabular}{lc}
\hline
Parameter & Value \\
\hline
Orbit altitude / carrier / bandwidth & 600\,km / 10.5\,GHz / 1\,MHz \\
Coverage radius / slant range & 150\,km / 600--618\,km \\
Feed--RIS distance $d_{\mathrm{SR}}$ & 5\,m \\
Sat. Tx / Rx gain; terminal gain & 30 / 33.4\,dBi; 10\,dBi \\
Rain/atmospheric margin & 3\,dB \\
Satellite antennas ($N_t$, $N_r$) & 4, 4 \\
RIS elements $M$ ($G$ groups) & 256 (16) \\
DL / UL users ($K_d$, $K_u$) & 2 / 2 \\
Satellite power $P_{\mathrm{sat}}$ & 50\,dBm \\
UL terminal power $P_u$ & 33\,dBm \\
Noise PSD & $-174$\,dBm/Hz \\
Rician factor & 10\,dB \\
Blocklength $n$ / BLER $\epsilon$ & 200 / $10^{-5}$ \\
Residual SI ratio $\rho_{\mathrm{SI}}$ & 10\,dB \\
Smooth-min $\beta$; $T_{\mathrm{warm}}$ / $T_{\mathrm{out}}$ & 20; 15 / 25 \\
Outer iterations per scheme & $T_{\mathrm{warm}}+2T_{\mathrm{out}}=65$ \\
\hline
\end{tabular}
\end{table}

\subsection{Convergence and Default Operating Point}
\begin{figure}[!t]
\centering
\includegraphics[width=0.86\linewidth]{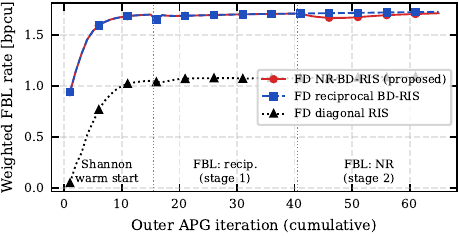}
\caption{Exact weighted FBL rate vs.\ cumulative outer iteration (default point, mean of 50 realizations); stage labels refer to the proposed pipeline.}
\label{fig:conv}
\end{figure}

Fig.~\ref{fig:conv} tracks the exact weighted FBL rate, averaged over the 50 realizations, along the cumulative outer iterations. In the proposed pipeline, the NR stage raises the batch-average objective only from 1.711 to 1.715\,bpcu, whereas continuing the reciprocal design for the same number of iterations reaches 1.729\,bpcu.

Table~\ref{tab:main} summarizes the default point. FD with BD-RIS attains 1.72--1.73\,bpcu, $84\%$ above the SI-free HD baseline, whereas diagonal RIS loses $37\%$ and has zero UL rate. Reciprocal BD-RIS is $0.008\pm0.002$\,bpcu ($0.45\%$) above the proposed NR design in weighted rate, but NR raises the UL minimum by $0.007\pm0.003$\,bpcu at a slightly lower DL rate. The Shannon-objective design, run through the identical pipeline and evaluated with~\eqref{eq:fbl}, is $0.007\pm0.002$\,bpcu above the FBL-aware design. In contrast, evaluating the proposed design with Shannon rates instead of~\eqref{eq:fbl} would report 2.11\,bpcu, a $23\%$ overestimate ($14\%$ on the DL and $86\%$ on the UL).

\begin{table}[!t]
\centering
\caption{Default point (bpcu; mean $\pm$ s.e.; $\Delta$: paired weighted-rate difference to the proposed design).}
\label{tab:main}
\setlength{\tabcolsep}{3pt}
\footnotesize
\resizebox{\columnwidth}{!}{%
\begin{tabular}{lcccc}
\hline
Scheme & DL min & UL min & Weighted & $\Delta$ \\
\hline
Proposed NR-BD-RIS & $3.036\pm.007$ & $0.407\pm.005$ & $1.721$ & -- \\
Reciprocal BD-RIS & $3.059\pm.006$ & $0.399\pm.004$ & $1.729$ & $+0.008\pm.002$ \\
Diagonal RIS & $2.183\pm.008$ & $0$ & $1.092$ & $-0.630\pm.005$ \\
Diagonal, 3 starts, $2\times$ fine-tuning & $2.255\pm.007$ & $0$ & $1.128$ & $-0.594\pm.005$ \\
Shannon-objective (NR) & $3.030\pm.007$ & $0.427\pm.003$ & $1.729$ & $+0.007\pm.002$ \\
HD NR-BD-RIS (SI-free) & $1.553\pm.003$ & $0.313\pm.001$ & $0.933$ & $-0.788\pm.003$ \\
\hline
\end{tabular}}
\end{table}

\subsection{Impact of Satellite Power}
\begin{figure}[!t]
\centering
\includegraphics[width=\linewidth]{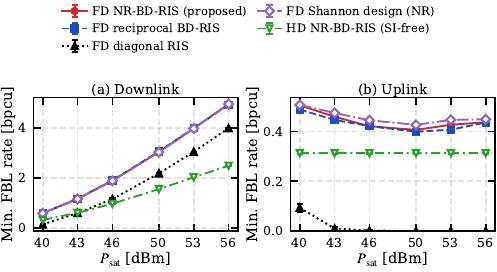}
\caption{Minimum per-user DL and UL FBL rates versus satellite transmit power $P_{\mathrm{sat}}$.}
\label{fig:psat}
\end{figure}

In Fig.~\ref{fig:psat}, the FD gain over HD grows from $72\%$ at 40\,dBm to $93\%$ at 56\,dBm. The NR-BD-RIS minimum DL rate rises from 0.59 to 4.96\,bpcu, whereas the minimum UL rate falls from 0.51\,bpcu at 40\,dBm to 0.41\,bpcu at 50\,dBm and then recovers to 0.44\,bpcu, reflecting the growth of residual SI with DL power. NR-BD-RIS exceeds reciprocal BD-RIS by $2.3\%$ at 40\,dBm (paired $t=6.7$), where the link budget is tight, by at most $0.63\%$ at other powers, and is $0.3\%$ and $0.5\%$ below it at 46 and 50\,dBm; its UL rate is higher by up to $4.9\%$ (53\,dBm). The Shannon-objective design tracks the FBL-aware design within $0.7\%$ at every power.

\subsection{Impact of Blocklength and BLER Target}
\begin{figure}[!t]
\centering
\includegraphics[width=\linewidth]{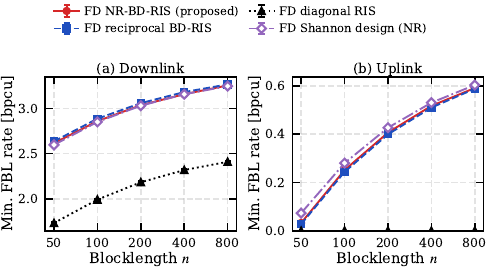}
\caption{Minimum per-user DL and UL FBL rates versus blocklength $n$; the Shannon-objective design is evaluated with~\eqref{eq:fbl} at each $n$.}
\label{fig:nblock}
\end{figure}

In Fig.~\ref{fig:nblock}, increasing $n$ from 50 to 800 raises the NR-BD-RIS minimum DL rate from 2.62 to 3.26\,bpcu and the minimum UL rate from 0.03 to 0.59\,bpcu. The low-SINR UL is far more sensitive: its rate nearly vanishes at $n=50$, whereas the DL loses only $20\%$ relative to $n=800$. Similarly, tightening $\epsilon$ from $10^{-3}$ to $10^{-7}$ at $n=200$ lowers the weighted rate from 1.83 to 1.63\,bpcu ($-11\%$), mostly through the UL (0.51 to 0.33\,bpcu). For every $n$ and $\epsilon$, the Shannon-objective design, evaluated with~\eqref{eq:fbl}, is within 0.011\,bpcu of the re-optimized FBL-aware design. Both objectives reach nearly the same point because, at the default SINRs, the slope of $R(\gamma,n,\epsilon)$ is only $13\%$ (UL, $\gamma\approx0.7$) and $0.2\%$ (DL, $\gamma\approx10$) below that of $\log_2(1+\gamma)$. Here, FBL theory thus matters for dimensioning rather than for beam design.

\subsection{Impact of RIS Size and Group Size}
\begin{figure}[!t]
\centering
\includegraphics[width=\linewidth]{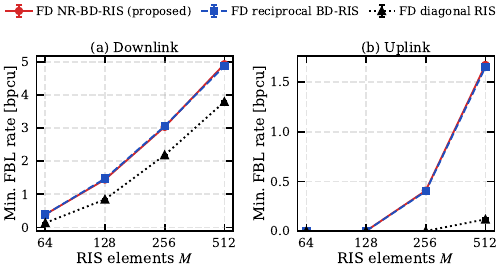}
\caption{Minimum per-user DL and UL FBL rates versus the number of RIS elements $M$ ($M_g=16$).}
\label{fig:msize}
\end{figure}

In Fig.~\ref{fig:msize}, the UL cannot close its link budget for $M\leq128$, where all UL rates are zero. At $M=512$, the NR-BD-RIS UL minimum reaches 1.67\,bpcu and NR exceeds reciprocal BD-RIS by $1.2\%$ (paired $t=16.8$, better in all 50 realizations), whereas at $M=128$ it is $1.9\%$ below. Diagonal RIS attains $63\%$ ($M=256$) and $59\%$ ($M=512$) of the proposed weighted rate.

\begin{figure}[!t]
\centering
\includegraphics[width=\linewidth]{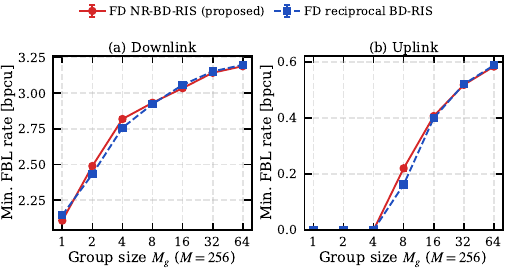}
\caption{Minimum per-user DL and UL FBL rates versus group size $M_g=M/G$ with $M=256$.}
\label{fig:group}
\end{figure}

In Fig.~\ref{fig:group}, the weighted NR rate grows from 1.05\,bpcu at $M_g=1$ to 1.89\,bpcu at $M_g=64$, and the UL needs $M_g\geq8$ to obtain a nonzero rate. NR-BD-RIS gains $2.2\%$--$2.4\%$ over reciprocal BD-RIS for $M_g=2$--8 (UL minimum at $M_g=8$: 0.22 vs.\ 0.16\,bpcu) but is within $0.5\%$ for $M_g\geq16$. At $M_g=1$, where both feasible sets reduce to the same phase vector, the two parameterizations still differ by $1.8\%$; this measures the variability of the first-order solver, so weighted differences of about $2\%$ cannot be attributed to non-reciprocity alone.

\subsection{Residual SI, Receive Antennas, and SI-CSI}
\begin{figure}[!t]
\centering
\includegraphics[width=\linewidth]{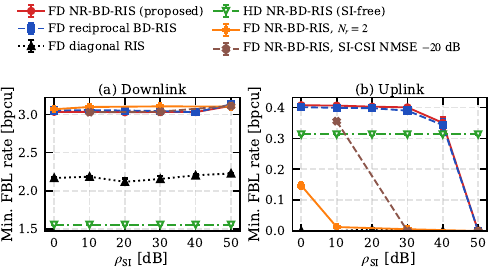}
\caption{Minimum per-user DL and UL FBL rates versus residual SI-to-noise ratio $\rho_{\mathrm{SI}}$, including $N_r=2<K_d+K_u$ and an SI-channel estimate with NMSE $=-20$\,dB.}
\label{fig:si}
\end{figure}

In Fig.~\ref{fig:si}, with $N_r=4$ and perfect SI-CSI, the NR-BD-RIS UL minimum stays at 0.40--0.41\,bpcu up to $\rho_{\mathrm{SI}}=30$\,dB, drops to 0.35\,bpcu at 40\,dB, and is zero at 50\,dB, where the optimizer abandons the UL and the DL rate rises to 3.11\,bpcu. Up to 40\,dB, the FD UL rate exceeds that of HD (0.31\,bpcu). As explained in Section~\ref{sec:problem}, four receive antennas can null the rank-2 SI and keep two dimensions for the two UL users. With $N_r=2<K_d+K_u$, this is impossible: the UL minimum is 0.15\,bpcu even at $\rho_{\mathrm{SI}}=0$\,dB and 0.01\,bpcu at 10\,dB, below the HD value of 0.29\,bpcu, although the weighted FD rate (1.56\,bpcu) still exceeds HD (0.92\,bpcu) through the DL. Nulling also requires accurate SI-CSI. When the combiner and precoder are designed with an SI-channel estimate of normalized mean-squared error (NMSE), the UL minimum at $\rho_{\mathrm{SI}}=10$\,dB is 0.40, 0.36, and 0.14\,bpcu for NMSE $=-30$, $-20$, and $-10$\,dB. At 30\,dB, it is 0.11\,bpcu for $-30$\,dB and zero otherwise. The unknown SI power, $\rho_{\mathrm{SI}}\cdot$NMSE, must thus stay about 10\,dB or more below the noise.

\subsection{Insertion Loss, Smoothing, and Solver Checks}
\label{sec:checks}
Non-reciprocal hardware incurs additional insertion loss, so practical blocks satisfy $\mathbf{\Theta}_g^H\mathbf{\Theta}_g=\eta\mathbf{I}$ with $\eta<1$. Since every user signal traverses the RIS once, this scales $\mathbf{g}_{d,k}$ and $\mathbf{g}_{u,\ell}$ by $\sqrt{\eta}$. Table~\ref{tab:robust} re-optimizes NR-BD-RIS with extra loss and compares it with lossless reciprocal BD-RIS. At 40\,dBm, the $2.3\%$ NR advantage turns into a $4.4\%$ deficit at 0.25\,dB, i.e., the break-even loss is about 0.1\,dB; at 50\,dBm, NR has no margin to lose. Realizing NR gains thus needs sub-0.1\,dB differential loss. For diagonal RIS, two additional random-phase restarts with twice the fine-tuning iterations raise the weighted rate by only 0.036\,bpcu and leave the UL at zero (Table~\ref{tab:main}). The zero UL rate is thus not an initialization artifact: unit-modulus phases cannot provide enough UL gain, so the weighted objective favors the DL.

\begin{table}[!t]
\centering
\caption{Weighted FBL rate (bpcu). Top: NR-BD-RIS with extra insertion loss vs.\ lossless reciprocal BD-RIS (R). Bottom: smoothing parameter $\beta$.}
\label{tab:robust}
\setlength{\tabcolsep}{3.2pt}
\footnotesize
\resizebox{\columnwidth}{!}{%
\begin{tabular}{lccccc|c}
\hline
Extra NR loss [dB] & 0 & 0.25 & 0.5 & 1 & 2 & R \\
\hline
$P_{\mathrm{sat}}=40$\,dBm & 0.549 & 0.513 & 0.480 & 0.416 & 0.305 & 0.537 \\
$P_{\mathrm{sat}}=50$\,dBm & 1.721 & 1.667 & 1.613 & 1.506 & 1.310 & 1.729 \\
\hline
$\beta$ & 5 & 10 & 20 & 50 & 100 & \\
\hline
NR-BD-RIS & 1.712 & 1.719 & 1.721 & 1.730 & 1.743 & \\
\hline
\end{tabular}}
\end{table}

\subsection{Discussion}
\label{sec:disc}

\textit{Role of non-reciprocity.} In our model, the residual SI path $\mathbf{H}_{\mathrm{SI}}$ bypasses the RIS, so $\mathbf{\Theta}$ cannot shape the SI. Non-reciprocity then only relaxes the coupling between the DL and UL alignment conditions, and symmetric unitary blocks, with $M_g(M_g+1)/2$ real degrees of freedom, appear to satisfy both when $M_g\geq16$. This is consistent with NR gains appearing mainly for small $M_g$, a tight link budget, or large $M$; they come from the UL at 40\,dBm and $M_g=8$, but from the DL for $M_g\leq4$, $M=512$, and 56\,dBm. Ref.~\cite{liu-tw-26} attributes its NR gain mainly to direction-dependent DL/UL beamforming and only qualitatively to handling RIS-reflected loop interference, which we lump into $\mathbf{H}_{\mathrm{SI}}$ and thus cannot capture.

\textit{CSI acquisition and Doppler.} Apart from the SI-CSI study above, the results assume perfect instantaneous CSI. Pilots consume part of the latency budget, e.g., $\frac{n-\tau_p}{n}R(\gamma,n-\tau_p,\epsilon)$ with $\tau_p$ pilots. At LEO speed ($\approx7.6$\,km/s), the maximum Doppler shift at 10.5\,GHz is about 266\,kHz. Its predictable part is pre-compensated from ephemeris and position information in NTN systems~\cite{3gpp-38821}, and the quasi-static model assumes that the residual variation within a short slot is small; across slots, channel aging requires prediction or tracking~\cite{wang-twc-26,saqib-twc-26}.

\textit{Real-time execution.} About 1.7\,s per solution far exceeds a millisecond-scale slot, so the algorithm is not meant to run per slot as implemented. Since the 10\,dB-Rician channels are LoS-dominated and follow from ephemeris and user positions, $\{\mathbf{\Theta}_g\}$ can be computed in advance once per beam dwell, while per slot only $\mathbf{W}$, $\mathbf{p}$, and the closed-form combiners are refreshed from a warm start; the fixed-iteration APG structure also suits deep unfolding~\cite{unfolding} and parallel block SVDs.

\section{Conclusion}

We developed an FBL URLLC beamforming framework for in-band FD LEO satellites with an on-board NR-BD-RIS and evaluated it against reciprocal, diagonal, Shannon-objective, and HD designs on common channel realizations with equal iteration budgets. FD with BD-RIS outperforms HD by $72\%$--$93\%$, and beyond-diagonal coupling is essential because diagonal RIS loses the UL except at low power or with $M=512$. Shannon-rate evaluation overestimates the achievable URLLC rate by $23\%$ ($86\%$ on the UL), yet an FBL-aware objective yields no gain over a Shannon-objective design evaluated with FBL rates, so FBL theory is essential for dimensioning rather than for beam design in this regime. Non-reciprocity changes the weighted rate by $-1.9\%$ to $+2.4\%$, and about 0.1\,dB of extra insertion loss offsets it. FD further requires $N_r\geq K_d+K_u$ and an SI-channel estimate whose unknown part stays at least about 10\,dB below the noise. Future work includes explicit RIS-reflected loop interference, per-direction rate constraints, robust designs with imperfect CSI and pilot allocation, and loss-aware hardware models.

\section*{Acknowledgment}
This research was supported by the ANCHOR Program through the Ulsan ANCHOR Center, funded by the Ministry of Education (MOE) and the Ulsan Metropolitan City, Republic of Korea (2026-ANCHOR-07-001).
This work was partially supported by the xGMobile Project (XGM-AFCCT-2026-8-27-1) with resources from EMBRAPII/MCTI (Grant 052/2023 PPI IoT/Manufatura 4.0), CNPq (302085/2025-4 and 306199/2025-4), FAPEMIG (APQ-05305-23, PPE-00124-23, and RED-00194-23), FINEP (No. 1060/2, Contract 01.25.0883.00), and RNP, with resources from MCTIC (Grant No. 01245.020548/2021-07), under the Brazil 6G Project of the Radiocommunication Reference Center of Inatel, Brazil. The authors also acknowledge the support of ABRINT, MODIRUM/GESPI, and NIC.br.


\end{document}

%% file: fig_sysmodel2.tex
\begin{tikzpicture}[x=1cm,y=1cm, font=\normalsize, >={Latex[length=2mm]},
  band/.style={draw=none},
  bandlbl/.style={rotate=90, font=\small\sffamily\bfseries},
  ant/.style={fill=#1, draw=black!70, line width=0.3pt},
  ray/.style={->, line width=0.9pt, #1},
  usr/.style={->, line width=0.8pt},
  lab/.style={font=\normalsize},
]
\newcommand{\antenna}[2]{
  \draw[black!70, line width=0.5pt] (#1,8.25) -- (#1,8.6);
  \filldraw[ant=#2] (#1-0.16,8.85) -- (#1+0.16,8.85) -- (#1,8.55) -- cycle;}
\newcommand{\phone}[3]{
  \filldraw[fill=#3, draw=black!65, rounded corners=1.2pt, line width=0.5pt] (#1-0.17,#2-0.3) rectangle (#1+0.17,#2+0.3);
  \fill[white, opacity=0.85] (#1-0.12,#2-0.21) rectangle (#1+0.12,#2+0.22);
  \fill[black!50] (#1-0.03,#2-0.27) rectangle (#1+0.03,#2-0.25);}
\newcommand{\phoneB}[2]{
  \filldraw[fill=blue!55!black, draw=black!80, rounded corners=1.2pt, line width=0.5pt] (#1-0.19,#2-0.33) rectangle (#1+0.19,#2+0.33);
  \fill[cyan!35!blue!45] (#1-0.13,#2-0.23) rectangle (#1+0.13,#2+0.24);}
\shade[top color=black!95!blue, bottom color=blue!25!black] (0,9.75) rectangle (20,11.2);
\fill[black!5]  (0,7.05) rectangle (20,9.75);
\fill[white]    (0,3.75) rectangle (20,7.05);
\fill[black!6]  (0,0)    rectangle (20,3.75);
\foreach \p in {(12.4,10.3),(14.1,10.9),(15.8,10.25),(17.5,10.8),(19.1,10.35),(18.3,10.05),(7.4,11.05),(13.2,11.0)}
  \fill[white, opacity=0.7] \p circle (0.02);
\node[anchor=west, text=white, font=\normalsize\sffamily\bfseries] at (0.2,10.85) {LEO SATELLITE PAYLOAD};
\node[anchor=west, text=white, font=\footnotesize\sffamily\bfseries] at (0.25,10.3) {(feeds + on-board NR-BD-RIS, not to scale)};
\node[bandlbl] at (0.35,8.4) {FEEDS};
\node[bandlbl, align=center] at (0.45,5.4) {ON-BOARD\\NR-BD-RIS};
\node[bandlbl, align=center] at (0.35,1.85) {GROUND USERS};
\begin{scope}[shift={(9.9,10.5)}, rotate=-6, scale=0.62]
  \foreach \s in {-1,1} {
    \begin{scope}[xscale=\s]
      \draw[black!60, line width=0.8pt] (0.45,0) -- (0.85,0);
      \filldraw[fill=blue!45!black, draw=black!70, line width=0.4pt] (0.85,-0.32) rectangle (3.0,0.32);
      \foreach \x in {1.21,1.57,1.93,2.29,2.65} \draw[white!60!blue, line width=0.3pt] (\x,-0.32) -- (\x,0.32);
      \draw[white!60!blue, line width=0.3pt] (0.85,0) -- (3.0,0);
    \end{scope}}
  \shade[left color=yellow!70!brown, right color=orange!60!brown, draw=black!70] (-0.45,-0.42) rectangle (0.45,0.42);
  \draw[black!40] (-0.45,0) -- (0.45,0) (0,-0.42) -- (0,0.42);
  \filldraw[fill=black!15, draw=black!70] (0.05,-0.42) -- (0.35,-0.42) -- (0.28,-0.62) -- (0.12,-0.62) -- cycle;
\end{scope}
\filldraw[fill=blue!12, draw=black!70] (2.6,7.95) rectangle (5.8,8.25);
\foreach \x in {3.1,3.6,4.1,4.6} \draw[black!50] (\x+0.25,7.95) -- (\x+0.25,8.25);
\node at (4.85,8.1) {$\cdots$};
\foreach \x/\c in {2.9/blue!30,3.4/blue!30,3.9/blue!30,4.4/blue!30,5.5/blue!30} \antenna{\x}{\c}
\node[left] at (2.6,8.1) {$N_t$};
\node[font=\normalsize\sffamily\bfseries] at (4.2,7.6) {Tx Array};
\filldraw[fill=blue!12, draw=black!70] (13.3,7.95) rectangle (16.5,8.25);
\foreach \x in {13.8,14.3,14.8,15.3} \draw[black!50] (\x+0.25,7.95) -- (\x+0.25,8.25);
\node at (15.55,8.1) {$\cdots$};
\foreach \x/\c in {13.6/orange!35,14.1/orange!35,14.6/orange!35,15.1/orange!35,16.2/orange!35} \antenna{\x}{\c}
\node[right] at (16.5,8.1) {$N_r$};
\node[font=\normalsize\sffamily\bfseries] at (14.9,7.6) {Rx Array};
\draw[->, line width=0.8pt, red!70!black, dashed] (5.8,8.1) -- node[above, text=black] {$\mathbf{H}_{\mathrm{SI}}$} (13.3,8.1);
\foreach \x/\c in {2.9/cyan!60!blue,3.9/teal!70,4.4/green!60!black,5.5/olive} \draw[ray=\c] (6.1,9.55) -- (\x+0.05,8.92);
\node[lab] at (4.4,9.5) {$\mathbf{W}$};
\foreach \x/\c in {13.6/cyan!60!blue,14.6/teal!70,15.1/orange!80!black,16.2/violet!70} \draw[ray=\c] (13.1,9.55) -- (\x-0.05,8.92);
\node[lab, anchor=west] at (14.6,9.5) {$\mathbf{v}_\ell$ (MMSE)};
\coordinate (S) at (6.6,4.15);
\begin{scope}[shift={(S)}, xslant=0.22, yscale=0.95]
  \fill[black!25] (0.05,-0.18) -- (5.6,-0.18) -- (5.6,0) -- (0,0) -- cycle;
  \filldraw[fill=black!8, draw=black!70, line width=0.6pt] (-0.15,-0.1) rectangle (5.75,2.75);
  \foreach \gx/\gy/\c in {0/1.35/red, 2.8/1.35/green, 0/0/blue, 2.8/0/violet} {
    \fill[\c!30] (\gx+0.05,\gy+0.05) rectangle (\gx+2.75,\gy+1.30);
    \foreach \i in {0,...,3} \foreach \j in {0,1} \coordinate (n\i\j) at (\gx+0.4+0.63*\i,\gy+0.35+0.6*\j);
    \foreach \a in {00,10,20,30,01,11,21,31} \foreach \b in {00,10,20,30,01,11,21,31} \draw[black!55, line width=0.15pt] (n\a) -- (n\b);
    \foreach \a in {00,10,20,30,01,11,21,31} \filldraw[fill=\c!70!black!80, draw=black!70, line width=0.3pt] ($(n\a)+(-0.07,-0.07)$) rectangle ++(0.14,0.14);
  }
  \draw[black!60, dashed, line width=0.4pt] (2.8,0) -- (2.8,2.7) (0,1.35) -- (5.6,1.35);
  \coordinate (risTL) at (0,2.7); \coordinate (risTR) at (5.6,2.7);
  \coordinate (risL) at (0,0.9); \coordinate (risR) at (5.6,0.9);
  \coordinate (risBL) at (0.6,0); \coordinate (risBR) at (5.0,0);
\end{scope}
\node at (9.6,3.47) {$M=G\,M_g$};
\fill[blue!8] (12.95,6.5) -- (16.3,6.9) -- (16.3,3.85) -- (12.45,4.75) -- cycle;
\draw[black!70, densely dotted, line width=0.6pt] (12.95,6.5) -- (16.3,6.9) (12.45,4.75) -- (16.3,3.85);

\newcommand{\lobe}[5]{
  \begin{scope}[shift={#1}, rotate=#2, scale=#3]
    \shade[left color=#4, right color=#5, opacity=0.85, draw=black!45, line width=0.3pt]
      (0,0) .. controls (0.22,0.2) and (0.85,0.22) .. (1,0) .. controls (0.85,-0.22) and (0.22,-0.2) .. (0,0);
    \fill[#4, opacity=0.45] (0,0) .. controls (0.04,0.1) and (0.14,0.17) .. (0.17,0.13) .. controls (0.14,0.07) and (0.05,0.02) .. (0,0);
    \fill[#4, opacity=0.45] (0,0) .. controls (0.04,-0.1) and (0.14,-0.17) .. (0.17,-0.13) .. controls (0.14,-0.07) and (0.05,-0.02) .. (0,0);
    \draw[black!55, line width=0.4pt, densely dashed] (0,0) -- (1.06,0);
  \end{scope}}
\lobe{(5.88,7.66)}{-43}{1.36}{teal!60}{yellow!50}
\node[lab] at (4.35,5.75) {$\mathbf{F}$};
\node[font=\small, align=center] at (4.35,5.05) {(Tx feed$\to$RIS,\\$d_{\mathrm{SR}}=5$\,m)};
\lobe{(13.3,7.66)}{-121}{1.02}{violet!50}{yellow!50}
\node[lab] at (14.75,5.75) {$\mathbf{E}$};
\node[font=\small, align=center] at (14.75,5.05) {(RIS$\to$Rx feed,\\$d_{\mathrm{SR}}=5$\,m)};
\begin{scope}[shift={(16.3,3.75)}]
  \filldraw[fill=white, draw=black!80, line width=0.8pt] (0,0.1) rectangle (3.6,3.25);
  \filldraw[fill=black!12, draw=black!80, line width=0.8pt] (0,2.85) rectangle (3.6,3.25);
  \node[font=\small\sffamily\bfseries] at (1.8,3.05) {INSET DETAIL BOX};
  \filldraw[fill=green!25, draw=black!70, densely dotted, rounded corners=7pt, line width=0.6pt] (0.12,0.8) rectangle (2.0,2.75);
  \node[font=\footnotesize] at (0.32,2.52) {$g$};
  \fill[blue!25] (0.55,2.25) -- (1.6,2.25) -- (1.6,1.2) -- cycle;
  \fill[yellow!45] (0.55,2.25) -- (0.55,1.2) -- (1.6,1.2) -- cycle;
  \draw[line width=0.7pt] (0.55,1.2) rectangle (1.6,2.25) (0.55,2.25) -- (1.6,1.2);
  \node at (1.3,1.95) {$\mathbf{\Theta}_g$};
  \foreach \y in {2.05,1.75,1.35} \draw[->, line width=0.5pt] (0.2,\y) -- (0.53,\y);
  \node[font=\footnotesize] at (0.36,1.57) {$\vdots$};
  \draw[->, line width=0.5pt] (1.0,0.9) -- (1.0,1.18);
  \draw[->, line width=0.5pt] (1.0,2.27) -- (1.0,2.68);
  \draw[->, line width=0.5pt] (1.4,2.68) -- (1.4,2.27);
  \draw[->, line width=0.5pt] (1.4,1.18) -- (1.4,0.9);
  \draw[->, line width=0.6pt] (1.62,1.72) -- (2.12,1.72);
  \node[font=\scriptsize] at (2.76,2.4) {$\mathbf{\Theta}_g^H\mathbf{\Theta}_g=\mathbf{I}$};
  \node[font=\tiny] at (2.76,2.08) {(unitary)};
  \node[font=\scriptsize] at (2.76,1.3) {$\mathbf{\Theta}_g\neq\mathbf{\Theta}_g^T$};
  \node[font=\tiny] at (2.81,0.98) {(non-reciprocal)};
  \draw[|<->|, line width=0.5pt] (0.55,0.62) -- node[below=-2pt, font=\footnotesize] {$M_g$} (1.6,0.62);
\end{scope}
\filldraw[fill=blue!15, draw=black!50, rounded corners=4pt] (2.55,1.55) rectangle (3.75,3.0);
\phoneB{2.85}{2.45} \phoneB{3.4}{2.0}
\node[lab] at (2.75,3.32) {$K_u$ UL users};
\phone{1.75}{2.15}{black!20} \phone{1.95}{0.95}{black!20} \phone{2.75}{0.75}{black!20} \phone{3.95}{1.0}{black!20}
\node at (3.4,0.75) {$\cdots$}; \node[rotate=-58] at (4.9,2.8) {$\cdots$};
\node[font=\small] at (2.9,0.15) {UL Users (Uplink)};
\draw[usr] (3.1,2.75) -- (7.0,5.0);
\draw[usr] (3.6,2.35) -- (7.0,4.8);
\draw[usr] (3.95,1.25) -- (7.0,4.6);
\foreach \d/\c in {0/teal!70,0.12/green!50!black,0.24/yellow!70!black,0.36/orange!70,0.48/violet!60,0.6/cyan!60!blue}
  \draw[\c, line width=1.1pt] ($(5.2,3.25)+(\d,0)+(-0.55,0.6)$) -- ++(1.1,-1.2);
\node[lab] at (4.35,4.05) {$\mathbf{g}_{u,\ell}$};
\node[lab] at (6.6,2.15) {$\mathbf{g}_{u,\ell}$};
\node[font=\small, align=center] at (6.6,1.45) {(Far-field UL$\to$RIS,\\Rician fading)};
\filldraw[fill=blue!15, draw=black!50, rounded corners=4pt] (14.15,1.4) rectangle (15.35,2.9);
\phoneB{14.45}{1.85} \phoneB{15.05}{2.4}
\node[lab] at (15.45,3.32) {$K_d$ DL users};
\phone{13.55}{1.0}{black!20} \phone{14.4}{0.75}{black!20} \phone{15.85}{2.25}{black!20} \phone{15.7}{1.05}{black!20}
\node at (15.1,0.8) {$\cdots$}; \node[rotate=60] at (13.4,2.3) {$\cdots$};
\node[font=\small] at (14.6,0.15) {DL Users (Downlink)};
\draw[usr] (12.25,5.0) -- (14.85,2.6);
\draw[usr] (12.25,4.75) -- (14.3,2.1);
\foreach \d/\c in {0/violet!60,0.12/orange!70,0.24/yellow!70!black,0.36/green!50!black,0.48/teal!70,0.6/cyan!60!blue}
  \draw[\c, line width=1.1pt] ($(12.55,3.25)+(\d,0)+(-0.55,-0.6)$) -- ++(1.1,1.2);
\node[lab] at (14.35,4.05) {$\mathbf{g}_{d,k}$};
\node[lab] at (12.2,2.15) {$\mathbf{g}_{d,k}$};
\node[font=\small, align=center] at (12.2,1.45) {(Far-field RIS$\to$DL,\\Rician fading)};
\node[anchor=west, font=\small] at (5.2,0.75) {At DL user $k$: $y_{d,k}=$ {\color{blue!60!black}[desired signal]} + {\color{red!60!black}[MUI]} + {\color{black!50}[noise]}};
\node[anchor=west, font=\small] at (5.2,0.25) {At satellite Rx: $y_{u,\ell}=$ {\color{blue!60!black}[UL signals]} + {\color{red!60!black}[SI]} + {\color{black!50}[noise]}};
\draw[line width=0.8pt] (16.6,3.25) -- (17.1,3.25); \node[anchor=west, font=\footnotesize] at (17.13,3.25) {Solid: desired signal};
\draw[line width=0.8pt, dashed, red!70!black] (16.6,2.82) -- (17.1,2.82); \node[anchor=west, font=\footnotesize] at (17.13,2.82) {Dashed: interference};
\filldraw[fill=white, draw=black!80, line width=0.7pt] (16.35,0.1) rectangle (19.9,2.35);
\node[font=\small\sffamily\bfseries] at (18.12,2.08) {FBL Parameters};
\node[font=\small] at (18.12,1.6) {$n$: blocklength};
\node[font=\small] at (18.12,1.1) {$\epsilon$: target BLER};
\node[font=\small] at (18.12,0.55) {$P_{\mathrm{sat}}, P_u$: power budgets};
\end{tikzpicture}